\documentclass[aps,pre,twocolumn,superscriptaddress,nofootinbib]{revtex4-2}

\usepackage{amsmath,amssymb,amsthm}
\usepackage{bm}
\usepackage{graphicx}
\usepackage{hyperref}
\usepackage{tikz}
\usepackage{cancel}

\begin{document}

\title{
Minimum Dissipation under Bounded Temperature Control
}


\author{Antonio Patrón-Castro}
\affiliation{Department of Physics, Simon Fraser University, Burnaby, British Columbia V5A 1S6, Canada}

\author{Carlos A. Plata}
\author{Antonio Prados}
\affiliation{Física Teórica, Multidisciplinary Unit for Energy Science, Universidad de Sevilla, Apartado de Correos 1065, E-41080 Sevilla, Spain}

\date{\today}

\begin{abstract} 
We investigate the minimum-entropy-production control of an overdamped Brownian particle confined in a static harmonic trap and immersed in a thermal bath whose temperature can be controlled within a finite interval. Using Pontryagin's maximum principle, we derive the optimal temperature protocols connecting two prescribed equilibrium states in a given time. When the unconstrained solution remains within the admissible temperature interval, the known Euler--Lagrange minimum-dissipation trajectory is recovered. When a temperature bound is exceeded and the transformation remains feasible, the optimal protocol develops an interior--boundary, or singular--bang, structure, for which we obtain analytical solutions for both heating and cooling. The minimum entropy production decreases strictly with the process duration, thus defining a speed--dissipation Pareto frontier. Finally, we quantify the excess entropy production induced by finite temperature bounds and unveil a pronounced heating--cooling asymmetry: lower temperature bounds impose a substantially larger relative thermodynamic penalty than upper temperature bounds. Our results provide a complete analytical characterisation of the interplay between bounded thermal control, finite-time driving, and dissipation. 
\end{abstract}

\maketitle


\section{Introduction}
\label{sec:introduction}

The optimisation of finite-time thermodynamic protocols is a central topic in both stochastic and finite-time thermodynamics~\cite{sekimoto_stochastic_2010,seifert_stochastic_2012,van_den_broeck_three_2010,guery-odelin_driving_2023,blaber_optimal_2023}. Since any finite-time process necessarily entails dissipation~\cite{salamon_thermodynamic_1983,sivak_thermodynamic_2012}, a fundamental question arises: how can a system be driven between prescribed initial and final states while minimising the associated entropy production?

In this context, a Brownian particle confined by a harmonic potential is a paradigmatic system, both theoretically and experimentally~\cite{blickle_realization_2012,martinez_brownian_2016,martinez_engineered_2016,chupeau_engineered_2018}: the model successfully captures the essential features of non-equilibrium transformations at the microscopic scale and, moreover, its dynamics remains analytically tractable.  As a consequence, it has become a standard benchmark for studying optimal driving protocols in stochastic systems~\cite{schmiedl_optimal_2007,gomez-marin_optimal_2008,aurell_optimal_2011,aurell_refined_2012,muratore-ginanneschi_extremals_2014,muratore-ginanneschi_application_2017,plata_optimal_2019,rosales-cabara_optimal_2020,baldovin_optimal_2025}, including mesoscopic heat engines~\cite{schmiedl_efficiency_2008,rana_single-particle_2014,martinez_colloidal_2017,plata_building_2020,nakamura_fast_2020,tu_abstract_2021,chen_optimal_2024,prieto-rodriguez_maximum-power_2025}.

The minimum-dissipation connection between two equilibrium states has attracted considerable attention in recent years. Most previous work has focused on isothermal connections, in which the control parameter is the stiffness of the harmonic trap, both in the overdamped~\cite{schmiedl_optimal_2007,schmiedl_efficiency_2008,plata_optimal_2019} and underdamped regimes~\cite{gomez-marin_optimal_2008,baldovin_optimal_2025}. Thermal control, in which the temperature of the thermal bath is the control parameter, has received comparatively less attention~\cite{chupeau_thermal_2018,gal_precooling_2020,patron_thermal_2022,pires_optimal_2023}. For unconstrained control, the minimum-dissipation problem has been formulated within the Euler--Lagrange framework, leading to a closed analytical solution for the optimal temperature protocol for a prescribed process duration~\cite{pires_optimal_2023}.

In real experiments, direct control of the bath temperature is not 
straightforward; instead, an effective increment above room temperature---up to thousands of kelvins---can be generated by subjecting the particle to an additional white noise forcing, such as that coming from a random electric field~\cite{martinez_effective_2013,ciliberto_experiments_2017}. Temperature controls are thus inherently bounded; neither arbitrarily high nor low temperatures can be implemented in practice. 

The presence of these physical limits fundamentally alters the structure of the optimisation problem. Standard variational methods are not designed to incorporate inequality constraints and, therefore, fail to directly provide the optimal solution when admissible controls are restricted to a finite interval~\cite{liberzon_calculus_2012}. The natural framework for addressing bounded controls is Pontryagin's maximum principle~\cite{pontryagin_mathematical_1987}. Beyond simply identifying optimal trajectories, Pontryagin's formalism determines precisely how the control interacts with the boundaries of the admissible region. A central issue is establishing whether the optimal solution remains entirely within the interior of the control domain or if it develops boundary segments where the control saturates one of the imposed limits.

The aims of the present work are twofold. The first objective is to provide a complete analytical solution of the minimum-dissipation problem for an overdamped Brownian particle under bounded temperature control. The second objective is to quantify and analyse the thermodynamic cost associated with the temperature bounds. We quantify this excess dissipation by analysing the speed--dissipation frontier generated by the bounded optimal protocols. We show that this frontier is strictly decreasing and convex, so that the family of optimal protocols admits a natural Pareto interpretation in terms of the competing objectives of reducing operation time and entropy production.

The paper is organised as follows. In Sec.~\ref{sec:model}, we introduce the model and formulate the optimisation problem. Section~\ref{sec:pontryagin} presents the Pontryagin formulation and the derivation of the unconstrained optimal control, while the ideal bounded case is revisited in Sec.~\ref{sec:ideal_bounds}. Section~\ref{sec:finite_bounds} is devoted to the analysis of finite temperature bounds. Section~\ref{sec:thermodynamic_cost} analyses the thermodynamic cost of bounded control, first through the resulting speed--dissipation frontier and then through the excess entropy production generated by finite temperature bounds. Finally, Sec.~\ref{sec:conclusions} summarises our main conclusions, with several technical details relegated to the Appendices.


\section{Model and Optimisation Problem}
\label{sec:model}

We consider an overdamped Brownian particle confined within a one-dimensional harmonic trap of stiffness $k$ and immersed in a thermal reservoir whose temperature $T(t)$ can be externally controlled. Throughout this work, both the trap stiffness and the friction coefficient $\gamma$ are assumed to be constant, while the temperature is restricted to the finite interval (control set)
\begin{equation}
T_{\min} \le T(t) \le T_{\max}.
\label{eq:bounds}
\end{equation}

For the connection of equilibrium states, the probability distribution function of the position remains Gaussian with zero mean for all times. Therefore, the state of the system is completely characterized by the variance of the particle position, $y(t) \equiv \langle x^2(t)\rangle$, which evolves following
\begin{equation}
\gamma \dot y(t) = -2ky(t) + 2k_{\rm B} T(t).
\end{equation}
For a fixed temperature $T$, the stationary solution is $y_{\mathrm{eq}} = {k_{\rm B} T}/{k}$, which corresponds to thermal equilibrium.

To simplify the mathematical analysis, we introduce dimensionless variables 
\begin{equation}
    T' = \frac{T}{T_{\rm i}}, \quad y' = \frac{y}{k_{\rm B} T_{\rm i}/k}, \quad t' = \frac{k t}{\gamma},
\end{equation}
i.e.~$T_{\rm i}\equiv T(0)$ has been chosen as the temperature unit. The evolution equation reduces to
\begin{equation}
\dot{y}'(t') = -2y'(t') + 2T'(t').
\label{eq:y_evolution}
\end{equation}
In what follows, we drop the primes from all dimensionless variables to maintain a clean notation.

We focus on processes connecting two equilibrium states corresponding to initial and final dimensionless temperatures $1$ and $T_{\rm f}$, respectively, in a given time $t_{\rm f}$. The variance must therefore satisfy the boundary conditions
\begin{equation}
y_{\rm i}\equiv y(0) = 1, \qquad y_{\rm f}\equiv y(t_{\rm f}) = T_{\rm f}. 
\label{eq:boundary_conditions}
\end{equation}
We are interested in minimising the irreversible entropy production in such a finite-time transformation. For our overdamped particle, the total irreversible entropy production over a process of duration $t_{\rm f}$ is~\cite{shiraishi2023introduction}
\begin{equation}
\Delta S_{\mathrm{ir}} = \int_0^{t_{\rm f}} {\rm d}t \, \sigma(t), \qquad \sigma(t) = \frac{\dot y^2(t)}{4 T(t) y(t)},
\label{eq:Sir}
\end{equation}
where $\sigma(t)$ is the entropy production rate.

The optimal control problem can now be stated precisely: find the temperature protocol $T(t)$ that minimises the total entropy production~\eqref{eq:Sir}, subject to the dynamical constraint~\eqref{eq:y_evolution}, the boundary conditions~\eqref{eq:boundary_conditions}, and the control bounds~\eqref{eq:bounds}. By using Eq.~\eqref{eq:y_evolution} to eliminate $\dot y(t)$, the minimisation of the entropy production is cast as a classic optimal-control problem with variable $y(t)$, control variable $T(t)$, and cost functional $J[y,T]$~\cite{pontryagin_mathematical_1987,liberzon_calculus_2012}:
\begin{equation}
\Delta S_{\mathrm{ir}} =  J[y,T] \equiv \int_0^{t_{\rm f}} {\rm d}t \, \frac{\left[-y(t) + T(t)\right]^2}{T(t) y(t)},
\label{eq:functional}
\end{equation}

In the absence of temperature bounds~\eqref{eq:bounds}, this minimisation can be successfully tackled via standard variational methods~\cite{pires_optimal_2023}. However, the introduction of inequality constraints fundamentally alters the mathematical structure of the problem, rendering Pontryagin's maximum principle the natural framework for its  analysis.


\section{Pontryagin Formulation and Interior Solution}
\label{sec:pontryagin}

Here, we formulate the minimisation of the entropy production within the framework of Pontryagin's maximum principle. By introducing the costate variable $p(t)$, Pontryagin's Hamiltonian is defined as
\begin{equation}
H(y,p;T) = -\frac{(T-y)^2}{Ty} + p(2T-2y).
\label{eq:Hamiltonian}
\end{equation}
The optimal control $T^*(t)$ is obtained by maximising this Hamiltonian with respect to the temperature $T$, within the admissible control interval defined in Eq.~\eqref{eq:bounds}. Associated with $T^*(t)$, there is an optimal trajectory $\{y^*(t), p^*(t)\}$ that satisfies the canonical equations
\begin{equation}
\dot y^* = \frac{\partial H}{\partial p}, \qquad \dot p^* = -\frac{\partial H}{\partial y}.
\label{eq:canonical}
\end{equation}

Let us first consider the case $T^*=T_{\rm int}$, where $T_{\rm int}$ lies strictly within the interior of the admissible domain~\eqref{eq:bounds}. To avoid cluttering, the asterisks will be suppressed hereafter, with the understanding that all state, costate, and control variables refer to their optimal profiles. Then, the maximisation of the Hamiltonian is given by
\begin{equation}
\left.\frac{\partial H}{\partial T}\right|_{T=T_{\rm int}} = 0 \implies T_{\rm int} = \frac{y}{\sqrt{1-2py}}.
\label{eq:stationarity-and-Tint}
\end{equation}
When it exists, this stationary point maximises
the Hamiltonian because it is strictly concave:
\begin{equation}
\label{eq:concave} 
\frac{\partial^2 H}{\partial T^2}
=
-\frac{8y}{T^3}<0,
\end{equation}
$y>0$ and $T>0$ along any physical trajectory. Therefore, whenever $T_{\min}\le T_{\rm int} \le T_{\max}$, we conclude that $T_{\rm int}$ provides the globally optimal control of the system.

Substituting $T_{\rm int}$ into the canonical equations~\eqref{eq:canonical} leads to the reduced dynamical system
\begin{subequations}\label{eq:reduced_dyn_system}
\begin{align}
\dot y &= -2y \left( 1 - \frac{1}{\sqrt{1-2py}} \right), 
\label{eq:yeq_reduced} \\
\dot p &= 2p \left( 1 - \frac{1}{\sqrt{1-2py}} \right). 
\label{eq:peq_reduced}
\end{align}   
\end{subequations}
Combining Eqs.~\eqref{eq:yeq_reduced} and~\eqref{eq:peq_reduced}, we get $\dot{y}/y=-\dot{p}/p$ and a first integral $g=yp$ is identified. We thus introduce the constant
\begin{equation}
G \equiv -\left( 1 - \frac{1}{\sqrt{1-2py}}\right),
\label{eq:G_definition}
\end{equation}
which, together with Eq.~\eqref{eq:boundary_conditions}, allows us to determine the initial value for $p(t)$:
\begin{equation}
p_{\rm i} \equiv p(t=0)= \frac{G(2+G)}{2(1+G)^2} .
\label{eq:pi}
\end{equation}

In terms of $G$, the system~\eqref{eq:reduced_dyn_system} decouples into $\dot y = 2Gy$, $\dot p = -2Gp$. Moreover, $T_{\rm int}$ in Eq.~\eqref{eq:stationarity-and-Tint} becomes proportional to $y$: 
\begin{subequations}\label{eq:yp_solution}
\begin{align}
y_{\rm int}(t) &= e^{2Gt}, \label{eq:yp_solution-a}\\
p_{\rm int}(t) &= p_{\rm i} e^{-2Gt}, \\
T_{\rm int}(t) & = (1+G) y(t)=(1+G)e^{2Gt}. \label{eq:yp_solution-c}
\end{align}
\end{subequations}
The subindex ``int'' stresses that all expressions in Eq.~\eqref{eq:yp_solution} refer to the interior solution, where the maximum of the Hamiltonian is determined by the stationarity condition in Eq.~\eqref{eq:stationarity-and-Tint}. Depending on the physical situation, the whole protocol admits an interior solution or not. Fixed all parameters---boundary conditions, process duration and control bounds---the particular constant value of $G$ along the interior arc can be obtained.

\section{Ideal Temperature Bounds}
\label{sec:ideal_bounds}

Let us start by considering the ideal scenario where the control set is bounded only by absolute zero, i.e.
\begin{equation}
T_{\min}=0, \qquad T_{\max}\rightarrow\infty.
\label{eq:ideal_bounds}
\end{equation}

In the following, we show that the interior solution is able to make the connection for the ideal bounds, when the considered connection is feasible. In this situation, the constant $G$ is determined by imposing the boundary condition at the final time $t_{\rm f}$ in Eq.~\eqref{eq:boundary_conditions}, $y(t_{\rm f})=T_{\rm f}$,
\begin{equation}
G = \frac{1}{2t_{\rm f}} \ln T_{\rm f}.
\label{eq:G_temperature}
\end{equation}
Then, both the time evolution of the variance and the associated temperature protocol in Eq.~\eqref{eq:yp_solution} are 
\begin{subequations}
   \begin{align}
    y_{\rm id}(t) & = \left(T_{\rm f}\right)^{t/t_{\rm f}} \\
    T_{\rm id}(t) & = \left[ 1 + \frac{1}{2t_{\rm f}} \ln\!\left(T_{\rm f} \right) \right] \left(T_{\rm f}\right)^{t/t_{\rm f}}.
    \label{eq:Tid}
\end{align} 
\end{subequations}
Equation~\eqref{eq:Tid} reproduces the solution derived via the Euler--Lagrange formalism in Ref.~\cite{pires_optimal_2023}. This equivalence is expected, as Pontryagin's maximum principle reduces to classical calculus of variations when the maximum of the Hamiltonian is determined by the stationarity condition $\partial_T H=0$ in Eq.~\eqref{eq:stationarity-and-Tint}~\cite{liberzon_calculus_2012}. 

The unconstrained protocol~\eqref{eq:Tid} provides the solution to the optimisation problem as long as the ideal temperature bounds~\eqref{eq:ideal_bounds} are not violated. This is the case when the prefactor in Eq.~\eqref{eq:Tid} remains strictly positive, i.e.
\begin{equation}
1 + \frac{1}{2t_{\rm f}} \ln T_{\rm f} > 0.
\label{eq:positivity}
\end{equation} 
Fundamental differences arise depending on whether the process corresponds to heating ($T_{\rm f}>1$) or cooling ($T_{\rm f}<1$). For heating, $\ln T_{\rm f}>0$ and Eq.~\eqref{eq:positivity} is automatically satisfied for all $t_{\rm f}$. Then, the unconstrained protocol~\eqref{eq:Tid} is well-defined for all $t_{\rm f}$, consistently with the vanishing duration of the heating brachistochrone in the limit $T_{\max}\to\infty$~\cite{patron_thermal_2022}. For cooling, $\ln T_{\rm f}<0$ and the situation is qualitatively different. Equation~\eqref{eq:positivity} now imposes a strict lower bound on the process duration:
\begin{equation}
t_{\rm f} \geq t^{\rm( B)}_{\rm {f,id}}= -\frac{1}{2} \ln T_{\rm f} .
\label{eq:cooling_threshold}
\end{equation}
This result is also consistent with the brachistochrone time for cooling in the ideal limit $T_{\min}\to 0^+$~\cite{patron_thermal_2022}. 

The above discussion entails that the unconstrained, Euler--Lagrange, solution remains valid for all feasible connections, i.e.~for all durations longer than the brachistochrone time---zero for heating and $t^{\rm( B)}_{\rm {f,id}}$ for cooling. In a wide class of optimisation problems, the Euler--Lagrange solution ceases to be physically meaningful well before the brachistochrone limit. Here, however, the admissibility of the unconstrained solution~\eqref{eq:Tid} for all $t_{\rm f}$ longer than the brachistochrone time stems from the fact that the unconstrained optimal protocol $T_{\rm id}$ never exceeds the ideal lower bound $T_{\min}=0$. 
\begin{figure}
\centering
\includegraphics[width=3.45in]{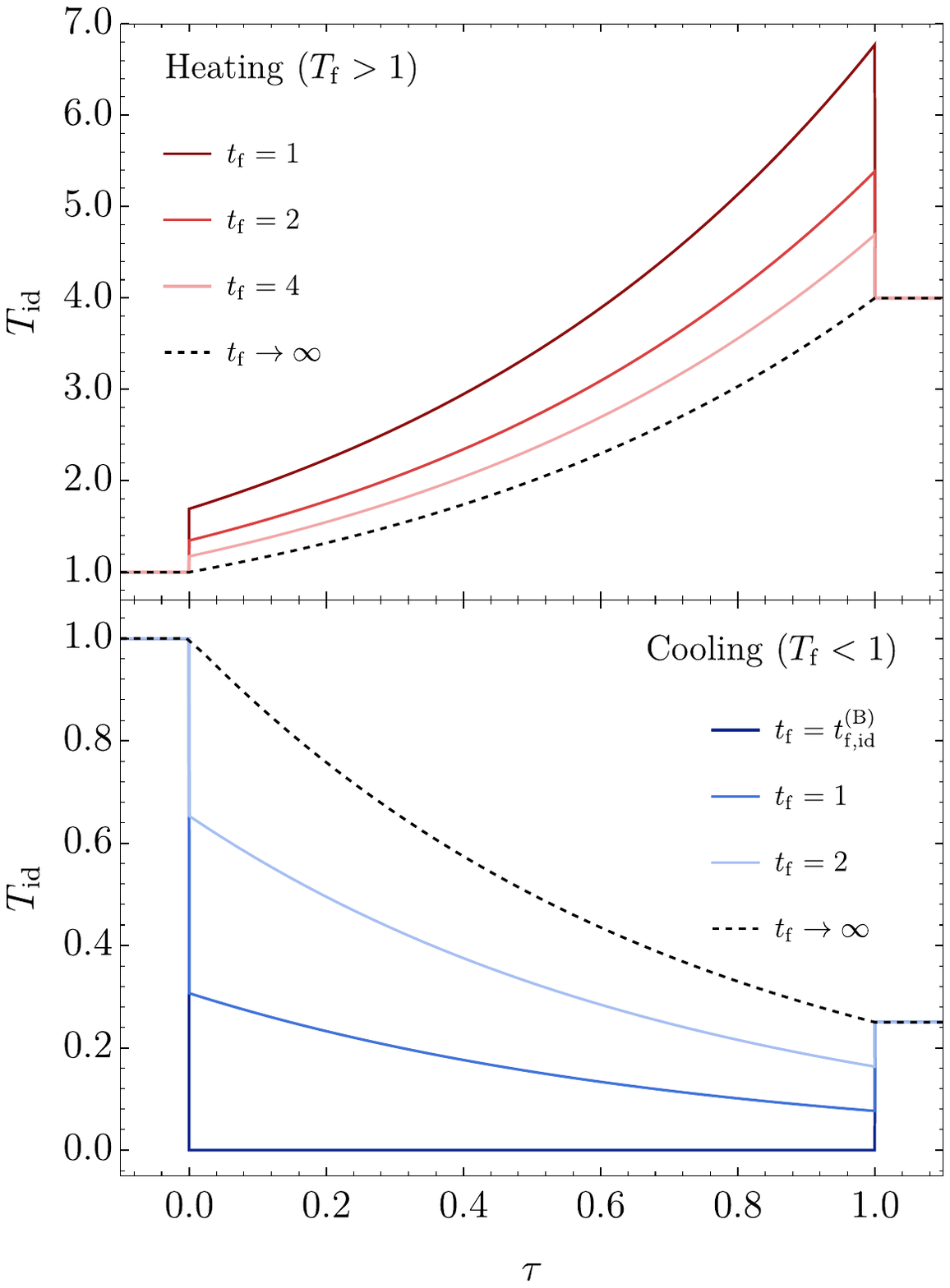}
\caption{
Unconstrained minimum-entropy-production protocols $T_{{\rm id}}$ as a function of the normalised time $\tau \equiv t/t_{\rm f}$. The top panel shows heating protocols with $T_{\rm f}=4$ for several values of $t_{\rm f}$, whereas the bottom panel shows cooling protocols with $T_{\rm f}=1/4$, with the duration being   bounded by the brachistochrone time $t_{\rm{f,id}}^{(\mathrm{B})}=\ln 2$ for the considered value of $T_{\rm f}$. For heating, $T_{{\rm id}}$ remains physically admissible for all $t_{\rm f}$. For cooling, $T_{{\rm id}}$ is progressively driven towards lower temperatures as $t_{\rm f}$ decreases, reaching absolute zero for $t_{\rm f}=t_{\rm{f,id}}^{(\mathrm{B})}$.
}
\label{fig:ideal_protocols}
\end{figure}
The behaviour of $T_{\rm id}$ as a function of the normalised time $\tau \equiv t/t_{\rm f}$ is illustrated in Fig.~\ref{fig:ideal_protocols}. For heating, the temperature increases monotonically over the $(0,\tau)$ interval and remains strictly positive regardless of the transformation time. For cooling processes, the prefactor in Eq.~\eqref{eq:Tid} monotonically decreases as $t_{\rm f}$ decreases, ultimately vanishing at the brachistochrone limit. For $t_{\rm f}=t^{\rm( B)}_{\rm {f,id}}$, $T_{\rm id}(t)=0$ and a single-bang protocol at zero temperature is the only way to make the connection. For $t_{\rm f}<t^{\rm( B)}_{\rm {f,id}}$, the connection is no longer feasible---the unconstrained trajectory yields unphysical negative temperatures.

The results in this section provides the basis for our investigation of finite temperature bounds in the following. Specifically, the onset of boundary-induced effects are determined by the conditions under which $T_{\rm id}(t)$ first intersects either $T_{\min}$ or $T_{\max}$.


\section{Finite Temperature Bounds}
\label{sec:finite_bounds}

We now turn our attention to the physically relevant scenario in which the temperature control is restricted to the finite interval in Eq.~\eqref{eq:bounds}, with
\begin{equation}
T_{\min} > 0, \qquad T_{\max} < \infty.
\label{eq:finite_bounds}
\end{equation}
The unconstrained solution $T_{{\rm id}}(t)$ remains valid only as long as the protocol  defined in Eq.~\eqref{eq:Tid} lies entirely within the admissible interval. When this condition is violated, the optimal protocol must be structurally modified to respect the imposed boundaries.

Taking into account that $T_{{\rm id}}(t)\propto(T_{\rm f})^{t/t_{\rm f}}$, the maximum (minimum) of $T_{{\rm id}}(t)$ in a heating (cooling) protocol is thus attained at $t=t_{\rm f}$.  Then, the unconstrained solution ceases to be valid for $t_{\rm f}<t_{\rm f}^{(1)}$, with $t_{\rm f}^{(1)}$ being determined by the condition
\begin{equation}
 \left( 1 + \frac{1}{2t_{\rm f}^{(1)}} \ln T_{\rm f} \right) T_{\rm f} = T_{\rm b},
\label{eq:maxTid}
\end{equation}
where we have introduced
\begin{equation}
\label{eq:Tb-def}
T_{\rm b}\equiv 
\begin{cases}
T_{\max}, & \text{for heating},
\\[1mm]
T_{\min}, & \text{for cooling},
\end{cases}
\end{equation}
Solving for $t_{\rm f}^{(1)}$, we get
\begin{equation}
\label{eq:def_t1}
t_{\rm f}^{(1)} = \frac{\ln T_{\rm f}}{2\left(\frac{T_{b}}{T_{\rm f}}-1\right)},
\end{equation}
which is valid for both heating and cooling. For $t_{\rm f} \ge t_{\rm f}^{(1)}$, the unconstrained protocol~\eqref{eq:Tid} remains entirely within the admissible interval and continues to be the optimal protocol. Different control profiles and new phenomena emerge exclusively for $t_{\rm f} < t_{\rm f}^{(1)}$.

The central result of the constrained optimisation problem can be formalised as follows:

\medskip

\textbf{Theorem.}
\emph{
Whenever the unconstrained optimal protocol $T_{\rm id}(t)$ exceeds the
admissible interval, the minimum entropy-production protocol
consists of two arcs joined at a switching time $t=t_{\rm s}$: (i) an interior or singular arc (verifying the stationarity condition
$\partial H/\partial T=0$) for $0<t<t_{\rm s}$,
and (ii) a boundary or bang arc at the
corresponding temperature bound $T_{\rm b}$ for $t_{\rm s}<t<t_{\rm f}$. The switching time $t_{\rm s}$ is determined by matching conditions at the junction of the two arcs. These conditions admit a unique solution, and therefore uniquely determine the optimal constrained protocol.
}

The proof of this theorem is divided into two parts.
Appendix~\ref{app:persistence} establishes the persistence of the boundary
arc once a temperature limit is reached, while we prove the uniqueness of the switching time and explicitly construct the optimal protocols below.

Heating and cooling protocols are studied together by using the notation $T_{\rm b}$, introduced in Eq.~\eqref{eq:Tb-def}. We recall that $T_{\rm id}(t)$ ceases to be admissible for short enough times, $t_{\rm f}< t_{\rm f}^{(1)}$. In this regime, we argue that the optimal control strategy features a single switching event at a time $t_{\rm s}$. Prior to this switching event, the control follows the interior trajectory determined by the stationarity condition $\partial_T H=0$ in Eq.~\eqref{eq:stationarity-and-Tint}, whereas on the subsequent interval it saturates at $T_{\rm b}$. Consequently, the optimal temperature protocol exhibits the piecewise structure
\begin{equation}
T(t) =
\begin{cases}
T_{\rm int}(t), & 0 < t < t_{\rm s}, \\[2mm]
T_{\rm b}, & t_{\rm s} < t < t_{\rm f}.
\end{cases}
\label{eq:switch_control}
\end{equation}

Likewise, the corresponding variance trajectory comprises two  branches. For $0 < t < t_{\rm s}$, the system evolves along the interior branch~\eqref{eq:yp_solution-a},
\begin{equation}
y(t) = e^{2Gt}, \qquad 0 < t < t_{\rm s}.
\label{eq:y1}
\end{equation}
Nevertheless, the constant $G$ cannot be obtained from the boundary condition at $t_{\rm f}$, since $t_{\rm s}<t_{\rm f}$. For the subsequent interval $t_{\rm s} < t < t_{\rm f}$, the temperature remains clamped at $T_{\rm b}$. Backward integration of Eq.~\eqref{eq:canonical} from the prescribed target state $y_{\rm f}$ in Eq.~\eqref{eq:boundary_conditions} yields
\begin{equation}
y(t) = T_{\rm b} + \left( T_{\rm f} - T_{\rm b} \right) e^{2(t_{\rm f}-t)}, \qquad t_{\rm s} < t < t_{\rm f}.
\label{eq:y2}
\end{equation}

The two unknowns $t_{\rm s}$ and $G$ are determined by enforcing the continuity of both the variance and the control at the junction point,
\begin{equation}
y(t_{\rm s}^-) = y(t_{\rm s}^+), \qquad T(t_{\rm s}^-) = T(t_{\rm s}^+).
\label{eq:matching}
\end{equation}
The former stems from $y$ verifying a first order differential equation, while the latter stems from the concavity of the Hamiltonian, Eq.~\eqref{eq:concave}, which ensures that the switching in the control occurs continuously.

Taking into account Eqs.~\eqref{eq:yp_solution-c} and \eqref{eq:switch_control}--\eqref{eq:y2}, the two matching conditions read
\begin{subequations}
\label{eq:matching_sys}
\begin{align}
e^{2Gt_{\rm s}}& =T_{\rm b}+(T_{\rm f}-T_{\rm b})e^{2(t_{\rm f} - t_{\rm s} )},\label{eq:matching1}
\\
(1+G)e^{2Gt_{\rm s}}&=T_{\rm b}.
\label{eq:matching2}
\end{align}
\end{subequations}
Subtracting Eq.~\eqref{eq:matching1} from \eqref{eq:matching2} yields 
\begin{equation}
    (T_{\rm b}-T_{\rm f})e^{2(t_{\rm f}-t_{\rm s})} 
    =G e^{2G t_{\rm s}},
\end{equation} 
which implies that $\operatorname{sgn}(G) =\operatorname{sgn}(T_{\rm b}-T_{\rm f})$, i.e.
\begin{subequations}
\begin{align} 
G&>0 \text{ for heating,}  &T_{\rm f}<T_{\rm b}=T_{\max}, \\
G&<0 \text{ for cooling,}  & T_{\rm f}>T_{\rm b}=T_{\min}.
\end{align}  
\end{subequations}
From Eq.~\eqref{eq:matching2}, $t_{\rm s}$ is solved as a function of $G$,
\begin{equation}
\label{eq:tswitch}
t_{\rm s}= \frac{1}{2G} \ln \left( \frac{T_{\rm b}}{1+G} \right).
\end{equation}
Physical solutions with $t_{\rm s}>0$ requires $T_{\rm b}/(1+G)$ greater (lower) than unity for heating (cooling).
Now, Eq.~\eqref{eq:matching1} gives $t_{\rm f}$ as a function of $G$:
\begin{equation}
\label{eq:bijection}
t_{\rm f}= \frac{1}{2G}\ln \left(\frac{T_{\rm b}}{1+G} \right) +\frac{1}{2} \ln \left[ \frac{GT_{\rm b}}{(1+G)(T_{\rm b}-T_{\rm f})} \right].
\end{equation}
Therefore, $t_{\rm f}$ is a monotonic function of $G$, since
\begin{equation}
\frac{dt_{\rm f}}{dG}=-\frac{\ln \left[\dfrac{T_{\rm b}}{1+G}\right]}{2G^2}=-\frac{t_{\rm s}}{G},
\label{eq:dtfdG}  
\end{equation}
has a well defined sign, negative for heating and positive for cooling.

Since Eq.~\eqref{eq:bijection} represents a bijection between $G$ and $t_{\rm f}$ in the considered regime, its inverse function provides a unique value of $G$ for a given $t_{\rm f}$, which, at the same time, gives a unique value of $t_{\rm s}$ using Eq.~\eqref{eq:tswitch}.

\subsection*{Limit cases}

A closed-form analytical solution for $t_{\rm s}$ and $G$ cannot be derived, because it is not possible to invert Eq.~\eqref{eq:bijection}. However, the mathematical structure of Eqs.~\eqref{eq:matching_sys} permits the identification of two key physical limits. 

First, we examine the threshold limit $t_{\rm s} \to t_{\rm f}^-$, where the boundary segment shrinks to zero duration and the unconstrained protocol is recovered. Setting $t_{\rm s} = t_{\rm f} - \Delta t$ and taking the limit $\Delta t \to 0^+$ yields
\begin{equation}
e^{2G^{(1)} t_{\rm f}} = T_{\rm f}, \qquad \left(1+G^{(1)}\right) e^{2G^{(1)} t_{\rm f}} = T_{\rm b},
\end{equation}
which gives
\begin{equation}\label{eq:G1}
G^{(1)} = \frac{T_{\rm b}}{T_{\rm f}}-1.
\end{equation}
As expected, this value is positive for heating and negative for cooling. By substituting $G^{(1)}$ into Eq.~\eqref{eq:bijection}, the critical time~\eqref{eq:def_t1} is readily recovered. Thus, this asymptotic limit corresponds to the very first intersection of the ideal unconstrained protocol with the bound.

The second, and physically more remarkable, asymptotic limit occurs when $t_{\rm s} \to 0^+$. In this case, the interior Pontryagin branch vanishes entirely, and the control protocol remains saturated throughout the entire process, $T(t) = T_{\max}$,  $0 \le t \le t_{\rm f}$.
Equation~\eqref{eq:matching_sys} gives
\begin{equation}
1= T_{\rm b}+(T_{\rm f}-T_{\rm b})e^{2G^{\rm{(B)}}t_{\rm f}}, \qquad 1+G^{\rm{(B)}} = T_{\rm b},
\end{equation}
which can be solved for $G^{\rm{(B)}}$.
\begin{equation}
G^{\rm{(B)}}=T_{\rm b}-1.
\label{eq:Gb}
\end{equation}
Again,  $G^{\rm{(B)}}$ is positive for heating and negative for cooling.
Solving now for the process duration yields
\begin{equation}
t_{\rm f}^{\rm (B)} = \frac{1}{2} \ln\!\left( \frac{T_{\rm b} - 1}{T_{\rm b} - T_{\rm f}} \right),
\label{eq:brach}
\end{equation}
which is precisely the brachistochrone time for finite bounds~\cite{patron_thermal_2022,ibanez_cost_2026}. 

The family of optimal protocols derived here continuously interpolates between the unconstrained minimum-entropy-production solution, for $t_{\rm s}\to t_{\rm f}^-$, and the fundamental brachistochrone limit, for $t_{\rm s}\to 0^+$, covering the full regime where the connection is feasible and the ideal protocol is not admissible. Regarding the critical values of $G$ within this matched regime, one obtains that
\begin{equation}
\underbrace{\left| \frac{T_{\rm b}}{T_{\rm f}}-1\right|}_{|G^{(1)}|} \leq |G| \leq \underbrace{|T_{\rm b}-1|}_{|G^{\rm{(B)}}|}.
\label{eq:G_range}
\end{equation} 
\begin{figure}[t]
\centering
\hspace*{-0.3cm}
\includegraphics[width=3.45in,clip=true]{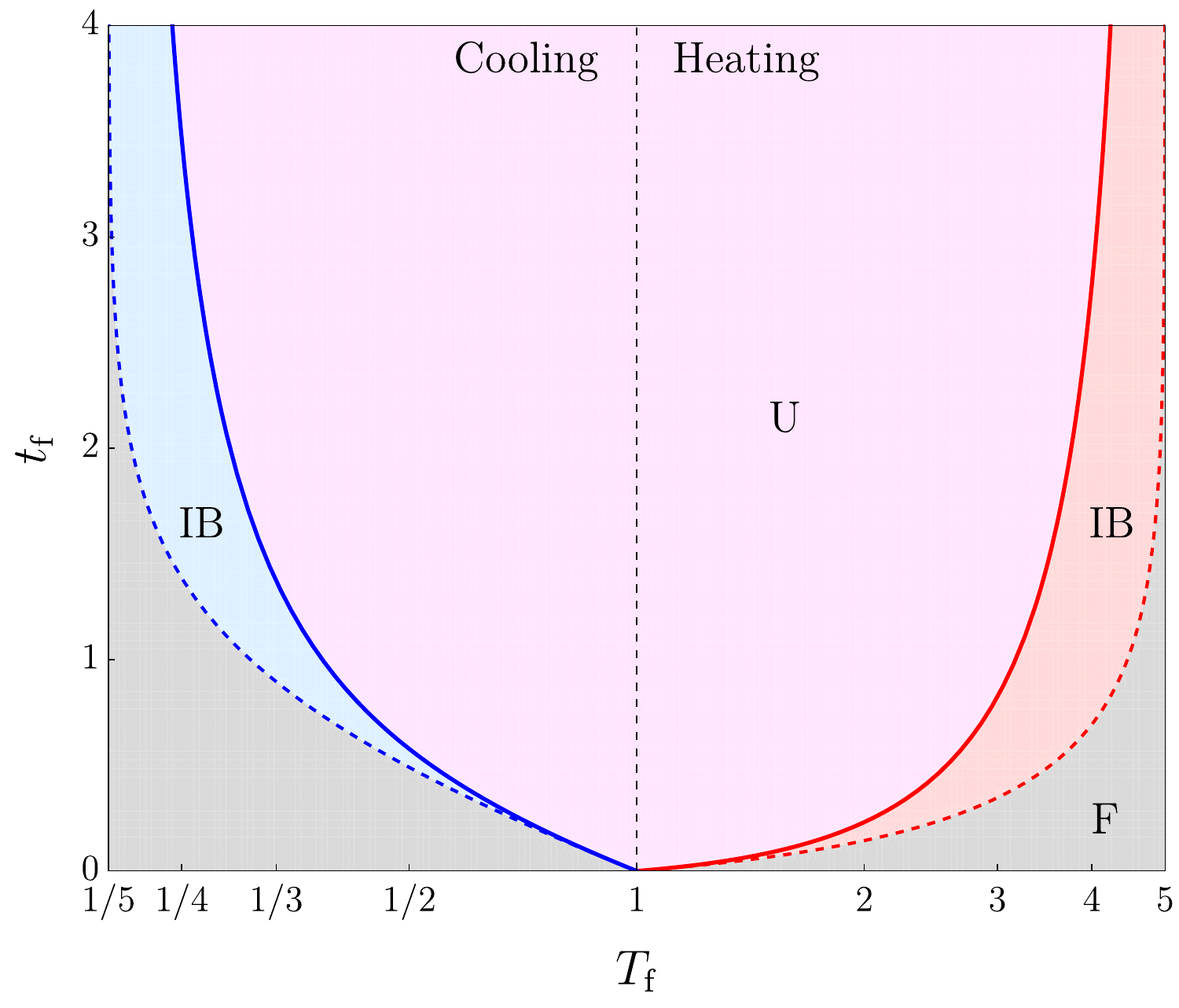}
\caption{
Phase diagram of the bounded minimum-entropy-production problem in the $(T_{\rm f}, t_{\rm f})$ parameter plane for bounds $T_{\min}=1/5$ and $T_{\max}=5$. The horizontal axis is displayed on a logarithmic scale to present heating and cooling transformations on a comparable footing. Red curves correspond to heating, $T_{\rm f}>1$, whereas blue curves correspond to cooling, $T_{\rm f}<1$. Solid curves represent the threshold times $t_{\rm f}^{(1)}$, at which the unconstrained optimal protocol first intersects the upper and lower temperature bounds. Dashed curves indicate the corresponding thermal brachistochrone times. Above the threshold curves, the unconstrained interior solution (magenta region U) is globally admissible. Between each threshold curve and its associated brachistochrone, the optimal protocol exhibits an interior--boundary structure (blue and red regions IB), consisting of an interior branch followed by a boundary branch at $T_{\max}$ (heating) or $T_{\min}$ (cooling). Grey regions (F) correspond to process durations shorter than the absolute brachistochrone limit and are therefore unreachable for the considered bounds.
}
\label{fig:phase_diagram}
\end{figure}

\subsection*{Phase diagram}

The results obtained above reveal a simple and transparent structure for the bounded temperature-control problem. The different dynamical regimes are summarised quantitatively in Fig.~\ref{fig:phase_diagram}, which presents the phase diagram for the control.
\begin{figure*}
\centering
\includegraphics[width=1\textwidth]{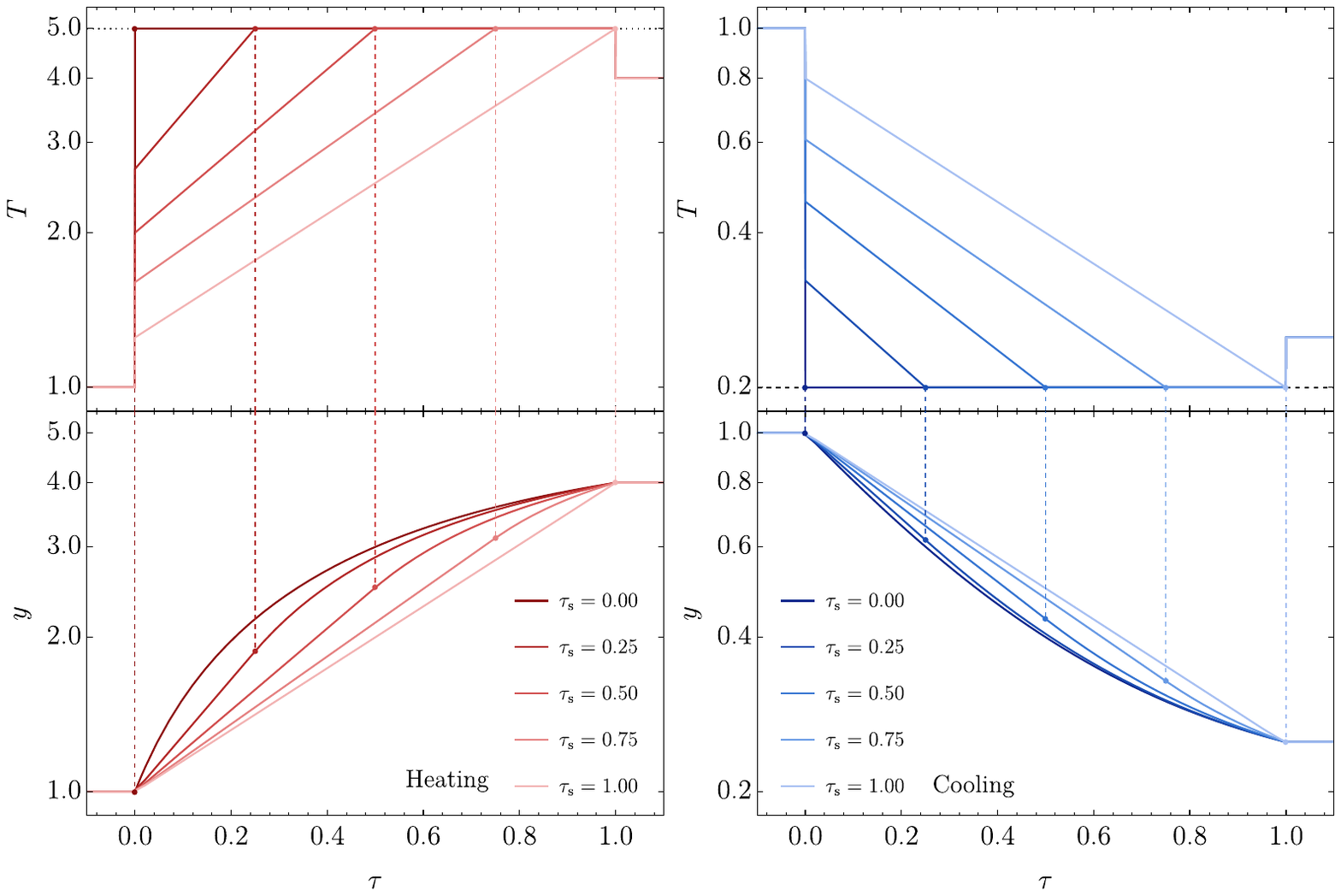}
\caption{
Optimal temperature protocols (top) and variance trajectories (bottom) for finite temperature bounds. Left panels correspond to heating, with $T_{\rm f}=4$ and $T_{\max}=5$, whereas right panels correspond to cooling, with $T_{\rm f}=1/4$ and $T_{\min}=1/5$. The curves represent different values of the reduced switching time $\tau_{\rm s}=t_{\rm s}/t_{\rm f}$, with $\tau=t/t_{\rm f}$. Each temperature protocol follows the interior branch until it reaches the corresponding temperature bound $T_{\rm b}$, on which it remains for the rest of the process. As $\tau_{\rm s}$ decreases, the boundary branch grows and the protocol approaches the brachistochrone limit, in which the whole process is performed at $T_{\rm b}$. The variance trajectories $y(\tau)$ are obtained from the matched interior and boundary solutions. In all cases, the vertical axis is plotted on a logarithmic scale, so that the exponential behaviour of the interior arc is represented as a linear evolution.
}
\label{fig:heating-cooling_switch}
\end{figure*}
Whenever the unconstrained protocol remains entirely within the admissible temperature interval, the optimal solution is given by Eq.~\eqref{eq:Tid}, and the control lies strictly in the interior of the admissible domain (unconstrained region U). The corresponding protocol is smooth and coincides with the solution derived via the standard Euler--Lagrange formalism~\cite{pires_optimal_2023}.

When the prescribed connection time $t_{\rm f}$ is shorter than the threshold value $t_{\rm f}^{(1)}$, defined by Eq.~\eqref{eq:def_t1}, the temperature bound prevents the use of the unconstrained solution. The optimal solution then develops a boundary arc and acquires an interior--boundary (or singular--bang, in the terminology commonly used in optimal control) structure (interior--boundary regions IB). The trajectory consists of an initial interior branch governed by the stationarity condition $\partial_T H=0$, directly followed by a boundary branch along which the temperature remains rigidly fixed at $T_{\rm b}$. The switching time $t_{\rm s}$ decreases with $t_{\rm f}$ and  vanishes for $t_{\rm f}=t_{\rm f}^{(B)}$, at which time the only feasible connection is the brachistochrone single-bang protocol. For $t_{\rm f}<t_{\rm f}^{\rm (B)}$, the connection between the initial and final equilibrium states is physically impossible (forbidden regions F).

The family of matched optimal protocols are illustrated in Fig.~\ref{fig:heating-cooling_switch}.
As before, we use the normalised time $\tau = t/t_{\rm f}$. The different profiles are parametrised by the normalised switching time $\tau_{\rm s} = t_{\rm s}/t_{\rm f}$. For $\tau < \tau_{\rm s}$, each protocol tracks the interior branch, whereas for $\tau \ge \tau_{\rm s}$ the temperature remains rigidly pinned to the  bound $T_{\rm b}$. As $\tau_{\rm s}$ decreases, the boundary branch accounts for a progressively longer fraction of the total process duration. In the limit $\tau_{\rm s} \to 0^+$, the interior branch disappears, recovering the brachistochrone with $T(\tau) = T_{\rm b}$ for all times. The corresponding variance trajectories are displayed in the right panel of both figures: all of them match the interior and boundary solutions via the continuity of both $y(\tau)$ and $dy(\tau)/d\tau$ at $\tau_{\rm s}$, the latter being a consequence of the continuity of the control temperature.

\section{Thermodynamic Cost of Finite-Temperature Bounds}
\label{sec:thermodynamic_cost}

In the previous section, we completely characterised the structure of the optimal temperature protocols under bounded control. A natural complementary question is to quantify the thermodynamic cost associated with these constraints. Specifically, one may ask how much additional entropy production is generated by imposing finite temperature bounds, relative to the corresponding unconstrained optimisation problem.

\subsection{Speed--Dissipation Frontier}
\label{subsec:speed-dissipation}

The minimum entropy production associated with the constrained optimal protocols can be obtained analytically by evaluating Eq.~\eqref{eq:Sir} over the matched interior--boundary solution. Specifically, for  $t_{\rm f}^{\rm(B)} \leq t_{\rm f} \leq t_{\rm f}^{(1)}$ we have
\begin{align} 
\Delta S_{\mathrm{ir}} ={}& \frac12\ln T_{\rm f} - \frac{1}{2(1+G)} \ln\!\left( \frac{T_{\rm b}}{1+G} \right) \nonumber\\ &+ \frac12 \left( \frac{1}{1+G} - \frac{T_{\rm f}}{T_{\rm b}} \right). 
\label{eq:Sir_bounded} 
\end{align} 
Calculation details are given in Appendix~\ref{app:entropy}. Together with Eq.~\eqref{eq:bijection}, Eq.~\eqref{eq:Sir_bounded} provides the minimum entropy production as a function of the connection time for interior--boundary protocols. For $t_{\rm f}\geq t_{\rm f}^{(1)}$, the optimal bounded protocol coincides with the unconstrained Euler--Lagrange solution. Its entropy production is therefore 
\begin{equation} 
\Delta S_{\mathrm{ir}}^{(\rm id)} = \frac{G^2}{1+G}\,t_{\rm f} = \frac{\left(\ln T_{\rm f}\right)^2} {2\left[2t_{\rm f}+\ln T_{\rm f}\right]}, 
\label{eq:Sir_ideal_tf} 
\end{equation} 
where Eq.~\eqref{eq:G_temperature} has been used. At the threshold $t_{\rm f}=t_{\rm f}^{(1)}$, the interior--boundary branch~\eqref{eq:Sir_bounded} smoothly joins the ideal branch~\eqref{eq:Sir_ideal_tf}, with continuity up to the second derivative.

\begin{figure}
\centering
\includegraphics[width=3.45in]{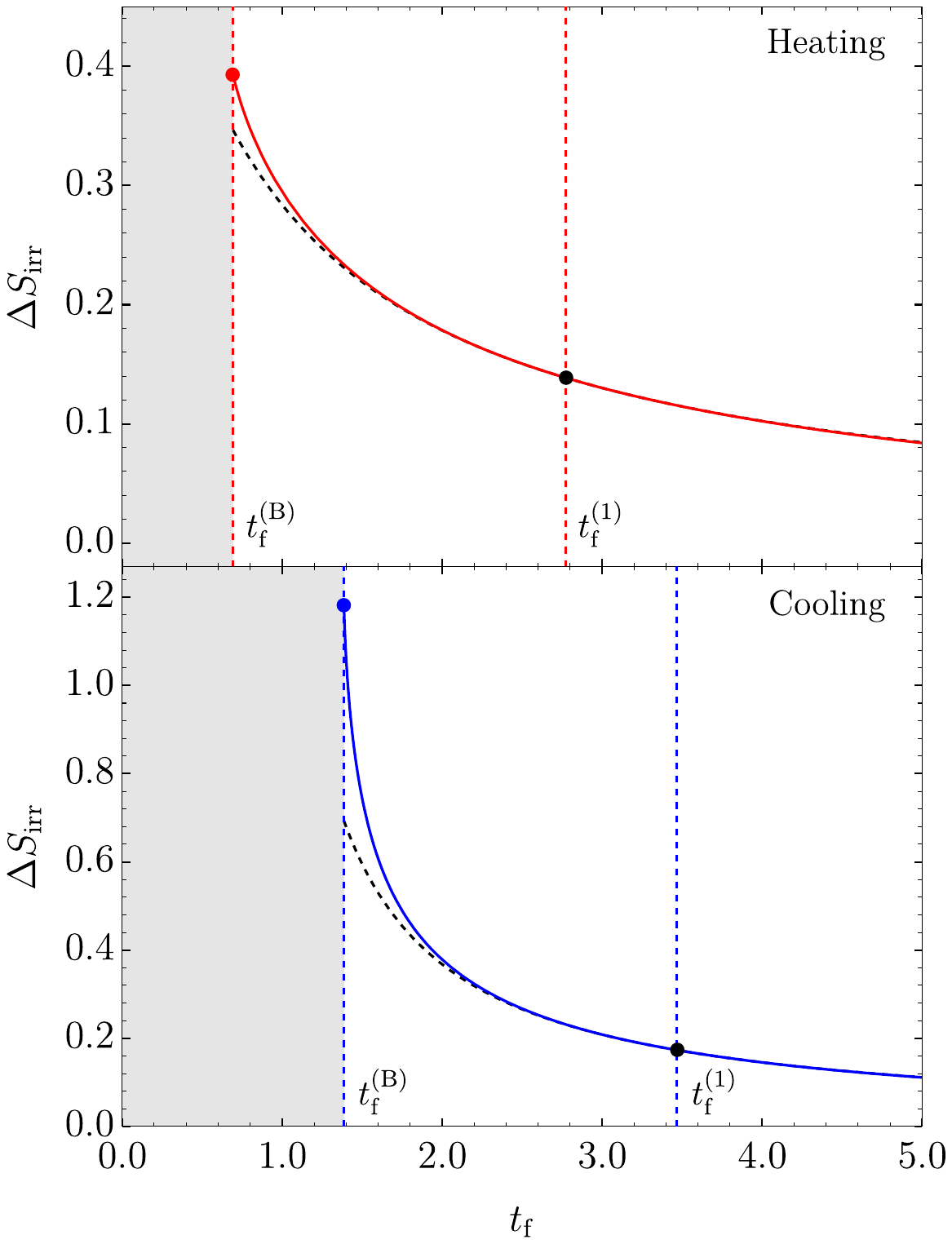}
\caption{
Speed--dissipation curves for the bounded temperature-control problem. The top and bottom panels correspond to heating and cooling, respectively. Solid coloured curves show the minimum entropy production under finite temperature bounds, while the corresponding ideal results are shown for comparison. The curves coincide above the threshold time $t_{\rm f}^{(1)}$ and separate below it, when the temperature bound modifies the optimal protocol. Each bounded curve terminates at the corresponding brachistochrone time $t_{\rm f}^{\rm(B)}$, below which the connection is not feasible.
}
\label{fig:speed_dissipation}
\end{figure}

Joining these two branches gives the minimum entropy production $\Delta S_{\mathrm{ir}}(t_{\rm f})$ for all admissible connection times, $t_{\rm f}\geq t_{\rm f}^{\rm(B)}$. The resulting curve describes the competition  between process duration and dissipation and is shown in Fig.~\ref{fig:speed_dissipation}, for the same target temperature $T_{\rm f}$, $T_{\min}\le T_{\rm f}\le T_{\max}$. For sufficiently long $t_{\rm f}$, $t_{\rm f}>t_{\rm f}^{(1)}$, the unconstrained solution does not exceed the bounds and both curves coincide. For shorter times, $t_{\rm f}<t_{\rm f}^{(1)}$, $\Delta S_{\mathrm{ir}}$ departs from the unconstrained reference: the finite bounds entail an increase of the dissipation cost. The constrained optimal curves end at the brachistochrone time $t_{\rm f}^{\rm (B)}$, which is the shortest admissible connection time for the considered bounds. As proved in Appendix~\ref{app:pareto}, the curve $\Delta S_{\mathrm{ir}}(t_{\rm f})$ is strictly decreasing and convex throughout its admissible domain.

The strictly decreasing character of $\Delta S_{\mathrm{ir}}(t_{\rm f})$ expresses an unavoidable trade-off between speed and dissipation. Increasing the process duration reduces the minimum entropy production, whereas accelerating the transformation necessarily increases its thermodynamic cost. Consequently, neither objective can be improved without worsening the other, and every point on the speed--dissipation curve is Pareto-optimal with respect to the two competing objectives of minimising $t_{\rm f}$ and $\Delta S_{\mathrm{ir}}$. The curve therefore constitutes the corresponding Pareto frontier.

Convexity provides additional information about the geometry of this
trade-off. Since the magnitude of the slope,
$\left|{\rm d}\Delta S_{\mathrm{ir}}/{\rm d}t_{\rm f}\right|$, decreases
monotonically with $t_{\rm f}$, the reduction in entropy production
achieved by providing additional time becomes progressively smaller.
Close to the brachistochrone, a modest increase in duration produces a
substantial decrease in dissipation. Conversely, in the long-time
regime, increasingly large increments in duration are required to
obtain comparable reductions. The speed--dissipation trade-off thus
exhibits diminishing thermodynamic returns.

Convexity also connects the fixed-time minimum-entropy-production
problem with the scalarised multi-objective formulation
\begin{equation}
\min_{t_{\rm f}\geq t_{\rm f}^{\rm(B)}}
\left[
t_{\rm f}
+
\lambda\Delta S_{\mathrm{ir}}(t_{\rm f})
\right],
\qquad
\lambda>0,
\label{eq:scalarised_problem}
\end{equation}
where $\lambda$ sets the relative weight assigned to dissipation. The
level sets of the scalarised objective are straight lines of slope
$-1/\lambda$ in the
$(t_{\rm f},\Delta S_{\mathrm{ir}})$ plane. An interior minimiser is
selected when 
\begin{equation}
1+
\lambda
\frac{{\rm d}\Delta S_{\mathrm{ir}}}{{\rm d}t_{\rm f}}
=0 \iff \lambda
=
-
\left(
\frac{{\rm d}\Delta S_{\mathrm{ir}}}
     {{\rm d}t_{\rm f}}
\right)^{-1}
>0.
\label{eq:ap_lambda}
\end{equation}
Thus, the slope of the Pareto frontier at the selected point is $-1/\lambda$, equal to that of the corresponding level line. Geometrically, an interior minimiser is therefore obtained when a level line is tangent to the Pareto frontier. Because the frontier is strictly convex and differentiable, each of its interior points is selected by a unique supporting tangent and therefore corresponds to a unique value of $\lambda$.

The discussion above entails that varying $\lambda$ scans the interior
of the speed--dissipation frontier. Since this frontier terminates at
$t_{\rm f}=t_{\rm f}^{\rm(B)}$, interior tangency is possible only for
\begin{equation}
\lambda>
\lambda_{\rm B}
\equiv
-
\left.
\left(
\frac{{\rm d}\Delta S_{\mathrm{ir}}}
     {{\rm d}t_{\rm f}}
\right)^{-1}
\right|_{t_{\rm f}=t_{\rm f}^{\rm(B)}}.
\label{eq:lambda_B}
\end{equation}
For $0<\lambda\leq\lambda_{\rm B}$, the scalarised objective is
minimised at the endpoint of the frontier, which corresponds to the
brachistochrone.

\subsection{Asymmetric Excess Entropy Production}
\label{subsec:asymmetric-excess}

The thermodynamic penalty implied by the finite-temperature bounds can be quantified through the relative excess entropy production
\begin{equation}
\delta
=
\frac{
\Delta S_{\mathrm{ir}}
-
\Delta S_{\mathrm{ir}}^{{(\rm id)}}
}
{
\Delta S_{\mathrm{ir}}^{{(\rm id)}}
},
\qquad \delta \ge 0.
\label{eq:delta_definition}
\end{equation}
In order to get a meaningful comparison, the entropy productions are computed for the same connection time $t_{\rm f}$ and target temperature $T_{\rm f}$, when both the ideal and finite-bound protocols exist---i.e.~for times longer than the brachistochrone time $t_{\rm f}^{\rm (B)}$ for bounded control.

Let us particularise $\delta$ for the brachistochrone, 
\begin{equation}
\delta_{\rm B}
=
\frac{
\Delta S_{\mathrm{ir}}^{\rm (B)}
-
\Delta S_{\mathrm{ir}}^{(\rm id, B)}
}
{
\Delta S_{\mathrm{ir}}^{(\rm id, B)}
},
\label{eq:deltaB}
\end{equation}
where 
\begin{subequations}
\begin{align}
\Delta S_{\mathrm{ir}}^{\rm (B)}
&\equiv \Delta S_{\mathrm{ir}}(t_{\rm f}=t_{\rm f}^{\rm (B)})
=
\frac12
\ln T_{\rm f}
+
\frac12
\frac{1-T_{\rm f}}{T_{\rm b}},
\label{eq:Sir_brach} \\
\Delta S_{\mathrm{ir}}^{(\rm id, B)}&\equiv \Delta S_{\mathrm{ir}}^{(\rm id)}(t_{\rm f}=t_{\rm f}^{\rm (B)})=
\frac{\left(\ln T_{\rm f}\right)^2}{2\ln \left[ \dfrac{(T_{\rm b}-1)T_{\rm f}}{T_{\rm b}-T_{\rm f}}\right]}.
\label{eq:deltaS_id_B}
\end{align}
\end{subequations}
Equation~\eqref{eq:Sir_brach} is obtained by substituting Eq.~\eqref{eq:Gb} into Eq.~\eqref{eq:Sir_bounded}, while Eq.~\eqref{eq:deltaS_id_B} follows from Eq.~\eqref{eq:Sir_ideal_tf} evaluated at the bounded brachistochrone time~\eqref{eq:brach}.

\begin{figure}
\centering
\includegraphics[width=0.43\textwidth]{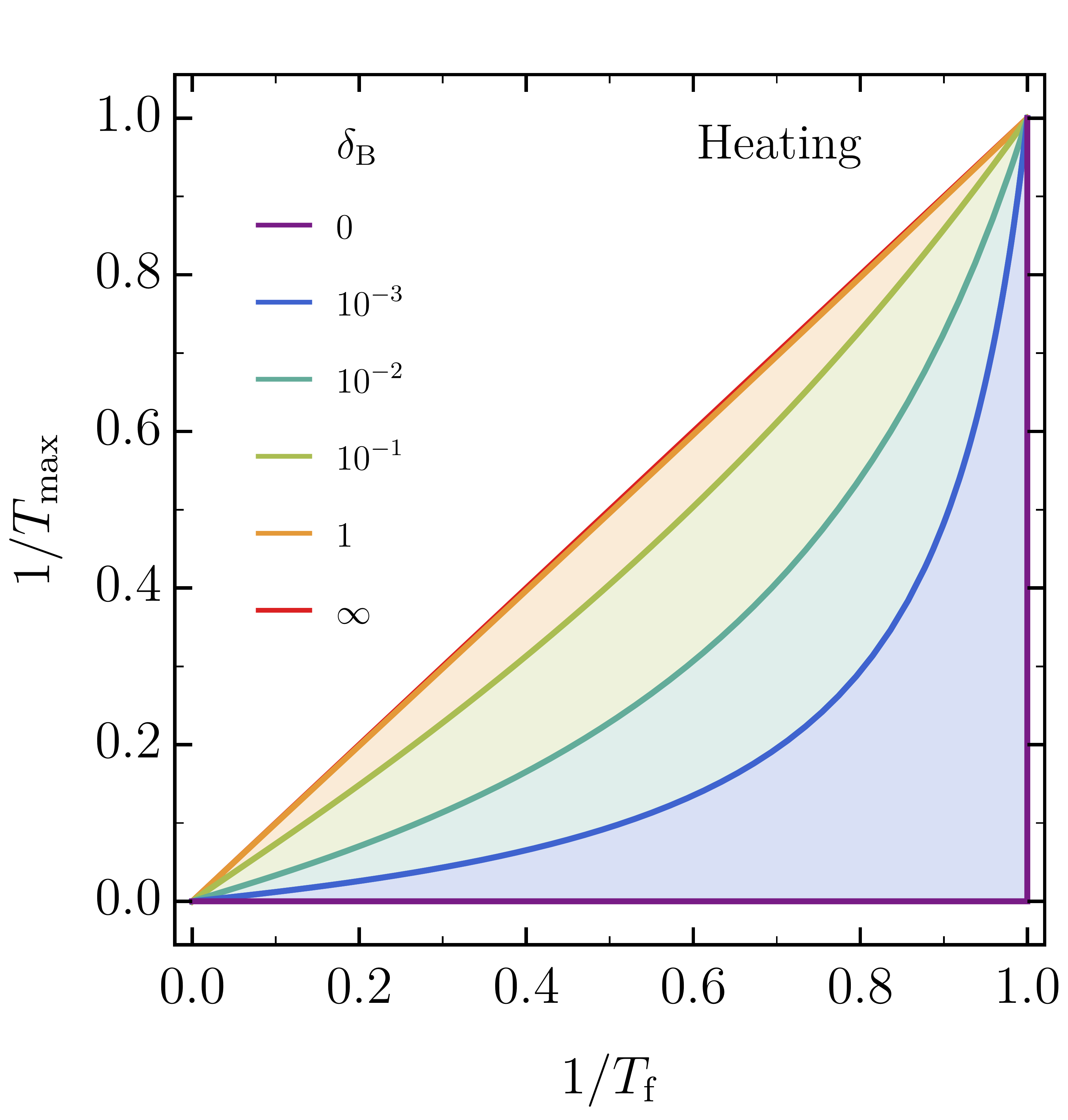}
\includegraphics[width=0.43\textwidth]{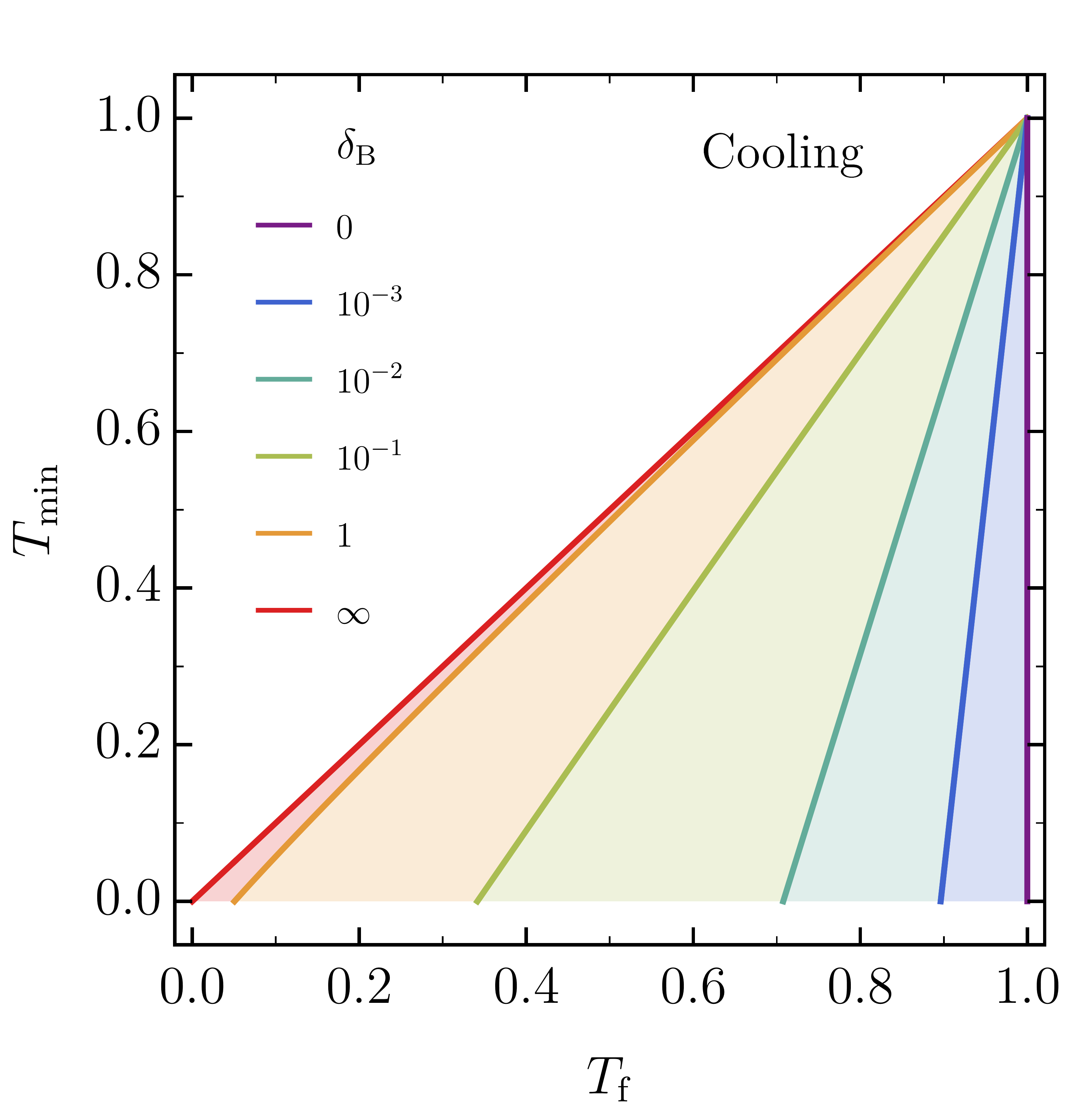}
\caption{Relative excess entropy production at the thermal brachistochrone, $\delta_{\rm B}$, defined in Eq.~\eqref{eq:deltaB}. The top panel corresponds to heating transformations and displays $\delta_{\rm B}$ in the parameter plane $(1/T_{\rm f},1/T_{\max})$. The bottom panel shows the analogous quantity for cooling transformations in the plane $(T_{\rm f},T_{\min})$. Contour lines indicate constant values of the relative excess dissipation. For heating, $\delta_{\rm B}$ vanishes in the ideal-bound limit $T_{\max}\to\infty$. For cooling, it approaches a finite non-zero value as $T_{\min}\to0^+$, reflecting the singular character of the ideal cooling brachistochrone. In both cases, the penalty diverges when the relevant temperature bound approaches the target temperature. Cooling transformations exhibit a substantially larger excess entropy production than their heating counterparts, revealing a marked asymmetry in the thermodynamic cost of bounded temperature control.
}
\label{fig:entropy_penalty}
\end{figure}

Figure~\ref{fig:entropy_penalty} illustrates the entropic penalty as a function of the target temperature for both heating and cooling. To facilitate their comparison, the heating results are represented in terms of the inverse temperatures $1/T_{\rm f}$ and $1/T_{\max}$. Several noteworthy features emerge. First, $\delta_{\rm B}$ diverges as the target temperature approaches the relevant bound, $T_{\rm f}\to T_{\rm b}$, because the entropy production of the bounded brachistochrone diverges in this limit. Second, in the no-transformation limit $T_{\rm f}\to 1$, the bounded and ideal entropy productions vanish with the same leading behaviour, and therefore $\delta_{\rm B}\to0$. Third, the ideal-bound limit at fixed $T_{\rm f}$ is qualitatively different for heating and cooling. For heating, both entropy productions approach the same finite value, $(\ln T_{\rm f})/2$, as $T_{\max}\to\infty$, and consequently $\delta_{\rm B}\to 0^+$. For cooling, both entropy productions diverge as $T_{\min}^{-1}$ when $T_{\min}\to 0^+$, but with different prefactors:
\begin{equation} 
\Delta S_{\mathrm{ir}}^{\rm(B)} \sim \frac{1-T_{\rm f}}{2T_{\min}}, \qquad \Delta S_{\mathrm{ir}}^{(\rm id,B)} \sim \frac{T_{\rm f}(\ln T_{\rm f})^2} {2(1-T_{\rm f})T_{\min}}, 
\end{equation} 
which yields the finite non-zero limit 
\begin{equation} 
\lim_{T_{\min}\to0^+}\delta_{\rm B} = 
\frac{(1-T_{\rm f})^2} {T_{\rm f}(\ln T_{\rm f})^2} -1. 
\label{eq:deltaB_zero_bound} 
\end{equation} 
This residual penalty is specific to the brachistochrone comparison: as $T_{\min}\to 0^+$, the bounded brachistochrone time simultaneously approaches the ideal minimum cooling time. If the connection time is instead kept fixed and strictly above the ideal brachistochrone time, the unconstrained protocol eventually lies entirely within the admissible temperature interval and the excess entropy production vanishes identically. Finally, the region of significant penalty is much larger for cooling than for heating, showing that cooling transformations are substantially more sensitive to the lower temperature bound.

The pronounced heating--cooling asymmetry reflects the fundamentally different roles played by the upper and lower temperature bounds. It can be further characterised analytically in the complementary singular limit in which the target equilibrium temperature approaches the corresponding bound: $T_{\rm f}\to T_{\max}^{-}$ for heating and $T_{\rm f}\to T_{\min}^{+}$ for cooling. As shown in Appendix~\ref{app:asymmetry}, the relative excess entropy production diverges logarithmically in both cases. However, for heating and cooling transformations related by temperature inversion, the coefficient of this divergence is always larger in the cooling case.

Interestingly, this asymmetry in the thermodynamic cost is qualitatively consistent with the heating--cooling asymmetry reported in recent studies of thermal relaxation \cite{lapolla_faster_2020,van_vu_toward_2021,ibanez_heating_2024}. Heating enhances thermal fluctuations and may facilitate faster equilibration compared with cooling. In particular, arbitrarily large thermal fluctuations allow the minimum heating connection time to vanish as $T_{\max}\to\infty$, whereas, even when thermal fluctuations are completely suppressed as $T_{\min}\to0^+$, the confinement dynamics imposes a finite minimum cooling time~\cite{patron_thermal_2022}.


\section{Conclusions} 
\label{sec:conclusions} 

We have obtained a complete analytical solution of the minimum-entropy-production problem for an overdamped Brownian particle under bounded temperature control. The presence of finite upper and lower temperature bounds gives rise to an optimal-control problem that is qualitatively different from that of the unconstrained case, requiring boundary (bang) arcs. By applying Pontryagin's maximum principle, we have characterised the full structure of the optimal protocols connecting two prescribed equilibrium states in finite time.

Our central result is that, whenever the unconstrained protocol exceeds a bound, the optimal protocol develops an
interior--boundary structure consisting of an interior arc followed by a boundary arc at the
temperature bound. We have proved that the matching conditions between these two arcs admit a unique solution, implying the existence of a unique switching event and therefore a unique optimal protocol. The resulting family of solutions continuously connects the unconstrained minimum-dissipation protocols~\cite{pires_optimal_2023} to the corresponding thermal brachistochrones~\cite{patron_thermal_2022,ibanez_cost_2026}. 

Beyond the exact construction of the optimal protocols, we have quantified the thermodynamic cost associated with finite temperature bounds. We have shown that the family of bounded optimal protocols defines a strictly decreasing and convex speed--dissipation frontier. This frontier provides a natural Pareto interpretation of the trade-off between operation time and entropy production: reducing the duration necessarily increases the minimum dissipation, while increasing the available time yields progressively smaller thermodynamic gains.

By comparing the entropy production of the bounded brachistochrones with that of the corresponding unconstrained minimum-dissipation trajectories performed over the same process duration, we have quantified the excess dissipation generated by finite temperature bounds. Our analysis reveals a pronounced heating--cooling asymmetry: finite upper temperature bounds produce a comparatively modest increase in entropy production, whereas lower temperature bounds can generate a substantially larger thermodynamic penalty. In particular, the relative penalty vanishes in the ideal heating limit $T_{\max}\to\infty$, but approaches a finite non-zero value in the ideal cooling limit $T_{\min}\to0^+$ when evaluated along the bounded brachistochrone. This singular behaviour results from the simultaneous approach to the ideal cooling brachistochrone time and disappears when the connection time is kept fixed above this minimum value. 

Despite the different mechanisms and settings involved, the asymmetry uncovered here may be regarded as an entropic counterpart of the heating--cooling asymmetry in relaxation times reported in recent studies \cite{lapolla_faster_2020,van_vu_toward_2021,ibanez_heating_2024}. Whereas enhanced thermal fluctuations can make heating arbitrarily fast, the complete suppression of thermal fluctuations still leaves a finite minimum cooling time~\cite{patron_thermal_2022}. This qualitative contrast is mirrored in the present problem: upper temperature bounds impose a comparatively modest entropic penalty, while lower temperature bounds have a much stronger impact on the thermodynamic cost. In general, our results show that thermal constraints can affect heating and cooling transformations in fundamentally different ways.

The present work provides a comparatively rare example of a bounded optimal-control problem in stochastic thermodynamics that admits a complete analytical solution. More broadly, it directly links control constraints, optimal thermodynamic performance, and the geometry of the speed--dissipation trade-off. Extending these ideas to more general stochastic systems, additional control variables, or multidimensional settings constitutes a promising avenue for future research.

\section*{Acknowledgments}
We acknowledge financial support from Grant PID2024-155268NB-I00 funded by MICIU/AEI/10.13039/501100011033/ FEDER, UE. We also acknowledge support from the applied research and innovation Project PPIT2024-31833, cofunded by EU--Ministerio de Hacienda y Función Pública--Fondos Europeos--Junta de Andalucía--Consejería de Universidad, Investigación e Innovación. A.P.C. acknowledges support from the Natural Sciences and Engineering Research Council of Canada (NSERC) Discovery Grant and Discovery Accelerator Supplement RGPIN-2020-04950.


\appendix

\medskip

\section{Persistence of the Boundary Arc}
\label{app:persistence}

In this Appendix, we show that once the solution is in a boundary arc, it cannot switch to any other arc. Hence, we establish that whenever the unconstrained solution exceeds a bound, the constrained optimal solution consists of a two-arc protocol that switches from an interior arc to a bang arc.

An important feature of our problem is the concavity shown in Eq.~\eqref{eq:concave}. This implies that there is only one possible stationary point of the Hamiltonian, which moves continuously in time according to Eq.~\eqref{eq:stationarity-and-Tint}. Therefore, the control must be continuous: the switching occurs continuously at the boundaries.     

In the following, we focus on proving the impossibility for switching from a boundary arc with $T=T_{\max}$ to an interior arc. Let $y_0$ and $p_0$ be the variance and the costate variable at the initial time $t_1$ of the boundary arc, and define $\tilde{t}=t-t_1$. Along such a boundary arc, the evolution equations~\eqref{eq:canonical} for $y(t)$ and $p(t)$ are easily solved for $t\ge t_1$:
\begin{subequations}
\label{eq:ev_bound}
\begin{align}
y(t)=&T_{\max}+(y_0-T_{\max})e^{-2\tilde{t}},\\
p(t)=&\dfrac{\left(\frac{e^{2\tilde t}T_{\max}}{T_{\max}-y_0}-1\right)^{-1}+e^{2\tilde t}\left(1+2p_0T_{\max}-\frac{T_{\max}}{y_0}\right)}{2T_{\max}},
\end{align}
\end{subequations}
Since we are in a maximum boundary arc, we need $T_0\equiv T_{\rm int}(t=t_1)\ge T_{\max}$. Using Eq.~\eqref{eq:stationarity-and-Tint}, $p_0$ can be written in terms of $T_0$ and $y_0$,
\begin{equation}
\label{eq:p_0}
p_0=\frac{T_0^2-y_0^2}{2T_0^2y_0}.
\end{equation}

In order to prove the persistence of the boundary arc, it suffices to show that $T_{\rm int}(t)$ is non-decreasing function of time and then there is no time $t>t_1$ such that $T_{\rm int}(t)=T_{\max}$. Substituting Eqs.~\eqref{eq:ev_bound} into Eq.~\eqref{eq:stationarity-and-Tint} and taking into account Eq.~\eqref{eq:p_0}, the stationary point moves according to
\begin{equation}
T_{\rm int}(\tilde t)= \dfrac{e^{-\tilde t}T_0\sqrt{T_{\max}\left[ y_0+(e^{2\tilde t}-1)T_{\max}\right]}}{\sqrt{e^{2\tilde t}T_{\max}y_0-\left(e^{2\tilde t}-1\right)T_0^2}}.
\end{equation}
Its first time derivative reads
\begin{align}
\frac{d}{d\tilde t}T_{\rm id}(\tilde t)=&e^{-\tilde t}T_0 T_{\max}^{1/2}\left[ y_0+(e^{2\tilde t}-1)T_{\max}\right]^{-1/2} \nonumber \\
&\times \left[ e^{2\tilde t}T_{\max}y_0-\left(e^{2\tilde t}-1\right)T_0^2\right]^{-3/2} F(e^{2\tilde t}),
\label{eq:Tint_dot}
\end{align}
where
\begin{subequations}
\begin{align}
F(x)=& Ax^2+Bx+C,\\
A=&(T_0^2-T_{\max}y_0)T_{\max},\\
B=&-2(T_{\max}-y_0)(T_0^2-T_{\max}y_0),\\
C=&(T_{\max}-y_0)T_0^2.
\end{align}
\end{subequations}
Whenever $T_{\rm int}$ is real, all factors in Eq.~\eqref{eq:Tint_dot} are positive since
\begin{equation}
\label{eq:inequal_app}
0<y_0<T_{\max}\leq T_0,
\end{equation}
and thus $dT_{\rm int}/dt$ is positive. The positiveness of $F$ can be shown as a consequence of the sign of the discriminant $\Delta=B^2-4AC$ for the equation $F(x)=0$, i.e.
\begin{equation}
\label{eq:discriminant}
\Delta= - 4y_0(T_{\max}-y_0) (T_{\max}^2+T_0^2-T_{\max}y_0)(T_0^2-T_{\max}y_0).
\end{equation} 
Equation~\eqref{eq:discriminant} provides $\Delta<0$ taking into account Eq.~\eqref{eq:inequal_app}, so $F(e^{2\tilde t})$ has the same sign as $C$, which is positive. This implies that no switching is possible, which ends the proof. 

The proof for the boundary arc with  $T=T_{\min}$ is completely analogous. The only change is that $T_{\max}$ becomes $T_{\min}$ and, accordingly, we need $T_0<T_{\min}$. Thus, inequality~\eqref{eq:inequal_app} becomes
\begin{equation}
\label{eq:inequal_app2}
0<T_0\leq T_{\min}<y_0.
\end{equation} 
Then, $F(e^{2\tilde t})$ is negative, because Eq.~\eqref{eq:inequal_app2} implies that all coefficients $\{A,B,C\}$ are negative. This proves the persistence of the boundary arc with  $T=T_{\min}$: if $T_{\rm int}$ starts below $T_{\min}$, it remains  below forever.

Since both boundary arcs are persistent, only three types of protocols can solve the optimal control problem. Namely: (i) a single interior arc, (ii) a single boundary arc, (iii) a protocol with only one switching from an interior arc to a boundary arc. Case (i) corresponds to the situation in which the unconstrained optimal solution remains valid because it does not exceed the bounds. Case (ii) is an extreme situation, since the final state is completely determined by the final time, yielding the brachistochrone protocol. Finally, case (iii) provides the Pontryagin candidate for the constrained optimal control problem, when the ideal protocol violates the prescribed bounds.

\section{Entropy Production for the Constrained Optimal Protocols}
\label{app:entropy}

In this Appendix, we derive the entropy production associated with the bounded optimal protocols discussed in Sec.~\ref{sec:thermodynamic_cost}. The calculation proceeds by evaluating the entropy-production functional~\eqref{eq:Sir} over the matched interior--boundary trajectories obtained in Sec.~\ref{sec:finite_bounds}. 

We start by computing the contribution arising from the interior branch and subsequently analyse the boundary contribution. The interior branch is valid for $t\in(0,t_{\rm s})$, let us denote by $\Delta S_{\mathrm{ir}}^{\mathrm{int}}$ the contribution to the entropy production from the interior branch.  Substituting Eqs.~\eqref{eq:stationarity-and-Tint}, \eqref{eq:yeq_reduced} and \eqref{eq:G_definition} into the entropy-production functional~\eqref{eq:Sir} yields
\begin{equation}
\Delta S_{\mathrm{ir}}^{\mathrm{int}}
=
\int_0^{t_{\rm s}}
\frac{G^2}
     {1+G}
\,{\rm d}t=
\frac{G^2}{1+G} t_{\rm s}.
\label{eq:app_entropy_interior}
\end{equation}
Introducing the value of the switching time from Eq.~\eqref{eq:tswitch}, the contribution can be expressed in terms of $G$
\begin{equation}
\Delta S_{\mathrm{ir}}^{\mathrm{int}}
=
\frac{G}{2(1+G)}
\ln\!\left[
\frac{T_{\rm b}}
     {1+G}
\right].
\label{eq:app_entropy_interior-v2}
\end{equation}

The boundary branch is valid for $t\in(t_{\rm s},t_{\rm f})$. Substituting Eq.~\eqref{eq:y2} into into
Eq.~\eqref{eq:Sir}, one gets
\begin{align}
\Delta S_{\mathrm{ir}}^{\mathrm{bnd}}
=&
\frac{\left(T_{\rm f}-T_{\rm b}\right)^2}{T_{\rm b}}
\int_{t_{\rm s}}^{t_{\rm f}}{\rm d}t  
\frac{
e^{4(t_{\rm f}-t)}
}
{
T_{\rm b}+
\left(T_{\rm f}-T_{\rm b}\right)e^{2(t_{\rm f}-t)}
}
\nonumber \\
=& \frac{1}{2}\ln \left [\frac{ T_{\rm f}}{T_{\rm b}e^{2t_{\rm s}}+(T_{\rm f}-T_{\rm b})e^{2t_{\rm f}}}\right] + t_{\rm s} \nonumber \\
&+  \frac{(T_{\rm f}- T_{\rm b})\left[e^{2(t_{\rm f}-t_{\rm s})}-1\right]}{2T_{\rm b}}.
\end{align}
Making use of Eqs.~\eqref{eq:tswitch} and \eqref{eq:bijection}, the contribution can be expressed in terms of $G$,
\begin{equation}
\Delta S_{\mathrm{ir}}^{\mathrm{bnd}}
=
\frac12
\ln\!\left[
\frac{T_{\rm f}(1+G)}
     {T_{\rm b}}
\right]
+
\frac12
\left(
\frac1{1+G}
-
\frac{T_{\rm f}}{T_{\rm b}}
\right).
\label{eq:app_entropy_boundary}
\end{equation}

Adding the interior and boundary contributions,
Eqs.~\eqref{eq:app_entropy_interior-v2}
and~\eqref{eq:app_entropy_boundary},
one obtains
Eq.~\eqref{eq:Sir_bounded} in the main text.


\section{Convex Speed--Dissipation Frontier}
\label{app:pareto}

In this Appendix, we analyse the dependence of the optimal entropy
production on the prescribed process duration. We show that the
family of bounded optimal protocols defines a strictly decreasing and
convex speed--dissipation trade-off curve. As a consequence, the same
family may be interpreted as the Pareto frontier of the associated
bi-objective optimisation problem.

\subsection{Monotonicity}

We first consider the constraint-active regime, where the optimal trajectory has an interior--boundary structure. In this regime, the entropy production is given by Eq.~\eqref{eq:Sir_bounded}, which we regard here as a function of the interior parameter $G$.

The physical range of $G$---positive for heating and negative for cooling ---is determined by the two limiting cases of
the active branch, as given by Eq.~\eqref{eq:G_range}. 
At the threshold, the boundary branch shrinks to
zero duration, while at the brachistochrone the interior branch
disappears. Thus, for heating,
\begin{equation}
\frac{T_{\rm b}}{T_{\rm f}}-1
\le G \le
T_{\rm b}-1,
\end{equation}
whereas for cooling the same two endpoints appear in the reversed
order,
\begin{equation}
{T_{\rm b}}-1
\le G \le
\frac{T_{\rm b}}{T_{\rm f}}-1 .
\end{equation}

Direct differentiation of Eq.~\eqref{eq:Sir_bounded} yields
\begin{equation}
\frac{{\rm d}\Delta S_{\mathrm{ir}}}{{\rm d}G}
=
\frac{\ln \left(\dfrac{T_{\rm b}}{1+G}\right)}
     {2(1+G)^2}.
\label{eq:pareto_dSdG}
\end{equation}
Taking into account Eqs.~\eqref{eq:pareto_dSdG} and \eqref{eq:dtfdG}, one obtains
\begin{equation}
\frac{{\rm d}\Delta S_{\mathrm{ir}}}{{\rm d}t_{\rm f}}
=
\frac{
\dfrac{{\rm d}\Delta S_{\mathrm{ir}}}{{\rm d}G}
}{
\dfrac{{\rm d}t_{\rm f}}{{\rm d}G}
}
=
-
\frac{G^2}
     {(1+G)^2}.
\label{eq:pareto_dSdt}
\end{equation}
Since $G\neq0$,
\begin{equation}
\frac{{\rm d}\Delta S_{\mathrm{ir}}}{{\rm d}t_{\rm f}}<0.
\end{equation}
When the ideal protocol is admissible, the entropy production is given by Eq.~\eqref{eq:Sir_ideal_tf}, which is obviously a decreasing function of $t_{\rm f}$. 
Hence, the minimum entropy production decreases monotonically with the
available process duration.

\subsection{Convexity}

Differentiating Eq.~\eqref{eq:pareto_dSdt} with respect to $G$ gives
\begin{equation}
\frac{{\rm d}}{{\rm d}G}
\left(
\frac{{\rm d}\Delta S_{\mathrm{ir}}}{{\rm d}t_{\rm f}}
\right)
=
-
\frac{2G}
     {(1+G)^3}.
\label{eq:pareto_dF_dG}
\end{equation}
Using the chain rule,
\begin{equation}
\frac{{\rm d}^2\Delta S_{\mathrm{ir}}}{{\rm d}t_{\rm f}^2}
=
\frac{\dfrac{{\rm d}}{{\rm d}G}
\left(
\dfrac{{\rm d}\Delta S_{\mathrm{ir}}}{{\rm d}t_{\rm f}}
\right)}{
\dfrac{{\rm d}t_{\rm f}}{{\rm d}G}}=\frac{4G^3}{(1+G)^3\ln \left(\dfrac{T_{\rm b}}{1+G}\right)}.
\label{eq:pareto_chain_conv}
\end{equation}
For heating processes, $G>0$ and $T_{\rm b}/(1+G)>1$ whereas for cooling processes, $-1<G<0$ and $0<T_{\rm b}/(1+G)<1$. Hence, one reaches that regardless considering heating or cooling processes, \begin{equation}
\frac{{\rm d}^2\Delta S_{\mathrm{ir}}}{{\rm d}t_{\rm f}^2}>0.
\end{equation}
for interior--boundary protocols.

When the unconstrained protocol does not exceed the bounds, the bounded optimum coincides with the unconstrained solution in Eq.~\eqref{eq:Sir_ideal_tf}.
This expression is also strictly decreasing and convex in its physical
domain. Moreover, at the threshold the two branches smoothly match with first and second continuous derivatives.
Therefore, the full
bounded optimal curve $\Delta S_{\mathrm{ir}}(t_{\rm f})$ is globally
decreasing and convex throughout its admissible domain.


\section{Asymptotic Heating--Cooling Asymmetry of the Entropic Penalty}
\label{app:asymmetry}

In this Appendix, we analyse the asymptotic behaviour of the
relative excess entropy production defined in
Eq.~\eqref{eq:deltaB}. The goal is to provide an analytical
explanation for the pronounced heating--cooling asymmetry
observed in Fig.~\ref{fig:entropy_penalty}.

We focus on the singular regime in which
the target equilibrium temperature approaches the temperature bound. 
For heating transformations, this corresponds
to $T_{\rm f} \to T_{\max}^-$, whereas for cooling
transformations it corresponds to
$T_{\rm f} \to T_{\min}^{+}$. For clarity, we denote by $t_{\rm B}^{\rm (h)}$ and $t_{\rm B}^{\rm (c)}$ the heating and cooling brachistochrone times in Eq.~\eqref{eq:brach}, respectively.

\subsection{Heating}

Let
\begin{equation}
m\equiv \frac{T_{\max}}{T_{\rm f}}=1+\varepsilon,
\qquad
\varepsilon\to0^{+},
\end{equation}
and define
\begin{equation}
r\equiv\frac{1}{T_{\rm f}},
\qquad
0<r<1.
\end{equation}

The heating brachistochrone time,
Eq.~\eqref{eq:brach}, can be written as
\begin{equation}
t_{\rm B}^{\rm (h)}
=
\frac12
\ln\!\left(
\frac{m-r}{m-1}
\right).
\end{equation}
Expanding for small $\varepsilon$ yields
\begin{equation}
t_{\rm B}^{\rm (h)}
=
\frac12\ln\frac1{\varepsilon}
+
\frac12\ln(1-r)
+
O(\varepsilon).
\label{eq:heat_tb_asym}
\end{equation}

The brachistochrone entropy production,
Eq.~\eqref{eq:Sir_brach}, becomes
\begin{equation}
\Delta S_{\mathrm{ir}}^{\rm (B,h)}
=
-\frac12\ln r
-\frac12\frac{1-r}{m},
\end{equation}
which approaches the finite limit
\begin{equation}
\Sigma_{\rm h}
\equiv
\frac12
\Big[
-\ln r-(1-r)
\Big].
\label{eq:Sigmah}
\end{equation}

In the same limit, the corresponding unconstrained entropy production
evaluated at the brachistochrone time, Eq.~\eqref{eq:deltaS_id_B}, has the asymptotic form
\begin{equation}
\Delta S_{\mathrm{ir}}^{{(\rm id)}}
\sim
\frac{\ln^2(1/r)}
     {2\ln(1/\varepsilon)},
\end{equation}
after taking into account Eq.~\eqref{eq:heat_tb_asym}.
Therefore, the leading behaviour of the relative excess entropy production at the brachistochrone is
\begin{equation}
\delta_{\rm B}^{\rm (h)}
\sim
\frac{2\Sigma_{\rm h}}
     {\ln^2(1/r)}
\,
\ln\frac1{\varepsilon}.
\label{eq:heating_div}
\end{equation}

\subsection{Cooling}

For cooling transformations, we introduce
\begin{equation}
s\equiv \frac{T_{\min}}{T_{\rm f}}
=
1-\varepsilon,
\qquad
\varepsilon\to0^{+},
\end{equation}
and
\begin{equation}
r\equiv T_{\rm f},
\qquad
0<r<1.
\end{equation}

The brachistochrone time,
Eq.~\eqref{eq:brach}, may be written as
\begin{equation}
t_{\rm B}^{\rm (c)}
=
\frac12
\ln
\left(
\frac{1-rs}
     {r(1-s)}
\right).
\end{equation}
Expanding around $\varepsilon=0$ gives
\begin{equation}
t_{\rm B}^{\rm (c)}
=
\frac12\ln\frac1{\varepsilon}
+
\frac12\ln\!\left(
\frac{1-r}{r}
\right)
+
O(\varepsilon).
\label{eq:cool_tb_asym}
\end{equation}

The brachistochrone entropy production becomes
\begin{equation}
\Delta S_{\mathrm{ir}}^{\rm (B,c)}
=
\frac12\ln r
+
\frac12\frac{1-r}{rs},
\end{equation}
which tends to the finite constant
\begin{equation}
\Sigma_{\rm c}
\equiv
\frac12
\left[
\frac{1-r}{r}
+\ln r
\right].
\label{eq:Sigmac}
\end{equation}

Proceeding exactly as in the heating case,
\begin{equation}
\Delta S_{\mathrm{ir}}^{{(\rm id)}}
\sim
\frac{\ln^2(1/r)}
     {2\ln(1/\varepsilon)},
\end{equation}
which leads to
\begin{equation}
\delta_{\rm B}^{\rm (c)}
\sim
\frac{2\Sigma_{\rm c}}
     {\ln^2(1/r)}
\,
\ln\frac1{\varepsilon}.
\label{eq:cooling_div}
\end{equation}

\subsection{Comparison}

Equations~\eqref{eq:heating_div}
and~\eqref{eq:cooling_div} show that both heating and
cooling penalties diverge logarithmically as the active
temperature bound approaches the target equilibrium
temperature. However, the corresponding prefactors differ.

Using Eqs.~\eqref{eq:Sigmah} and~\eqref{eq:Sigmac}, we get
\begin{equation}
\Sigma_{\rm c}-\Sigma_{\rm h}
= f(r)
\equiv
\frac12
(1-r)
\left(
1+\frac1r
\right)
+\ln r .
\end{equation}
The function $f(r)$ verifies
\begin{equation}
f(1)=0, \qquad 
f'(r)
=
-\frac{(1-r)^2}{r^2}
\le 0 \implies f(r)>0.
\end{equation}
Hence, we conclude that
\begin{equation}
\Sigma_{\rm c}>\Sigma_{\rm h},
\end{equation}
and, consequently,
\begin{equation}
\delta_{\rm B}^{\rm (c)}
>
\delta_{\rm B}^{\rm (h)}
\end{equation}
throughout the singular regime where the active
temperature bound $T_{\rm b}$ approaches the target 
temperature $T_{\rm f}$.

The asymptotic divergence is therefore logarithmic in both
heating and cooling transformations, but the divergence is
always stronger for cooling, providing an analytical
explanation for the pronounced asymmetry observed in
Fig.~\ref{fig:entropy_penalty}.


\bibliography{Mi-biblioteca-8-jul-2026}

\end{document}